\documentclass[amsmath]{aastex702}

\begin{document}

\title{A 17~yr Dimming of the Sun-like Star YZ Cephei in a Century of Harvard Photographic Plates}

\author[0009-0003-1868-2847]{Brian Liu}
\affiliation{Henry M. Gunn High School, Palo Alto, CA 94306, USA}
\email[show]{liubrian777@gmail.com}

\begin{abstract}
We report a 17 yr, 1.1 mag dimming event of the G0 dwarf YZ Cephei (YZ Cep), which we found in a search of a century of photographic plates. Years-long stellar occultations reveal circumstellar structure, but modern time-domain surveys span one to three decades and miss occultations that ended before they began. We searched the Digital Access to a Sky Century @ Harvard (DASCH) light curves of 218,695 stars with $10<B<13.5$ in 9,000 random fields within $10\arcdeg$ of the Galactic plane. The corrected pipeline placed 43\%--59\% of injected 1.0--2.5 mag, 12--20 yr dimmings on its list for visual review. YZ Cep, at a distance of 255 pc, was the only star that survived vetting and review. It was faint in every season from 1924 through 1940, by a median 1.10 mag in $B$ on plates deep enough to detect it throughout. The dimming lasted 16.4--17.2 yr. Plates from Hamburg and Bamberg Observatories and the 1925 Yerkes plate of its discovery also show the dimming, and on 339 of 341 DASCH plates from the dimming YZ Cep is fainter than color-matched comparison stars on the same plate. Plate pairs taken 1--4 days apart during the dimming differ by 0.7--1.4 mag. The star's lithium line, H$\alpha$ absorption, X-ray non-detection, and isochrone age of 9.0 Gyr (68\% interval 7.0--11.0 Gyr) argue against youth. It has a warm infrared excess and dims irregularly in modern data. One event implies a rate of $(1.3$--$1.7)\times10^{-5}$ such dimmings per star per century.
\end{abstract}


\section{Introduction} \label{sec:intro}

A star that dims for months or years because material passes in front of it reveals circumstellar structure that is usually too small to image directly. One example is $\epsilon$~Aurigae, which is eclipsed for 18 months every 27.1 yr by an opaque, tilted disk around a companion \citep{Kloppenborg2010}. Time-domain surveys have since found giant stars eclipsed for years, in the proposed models by disks around companions. TYC~2505-672-1 dims by 4.5 mag for 3.45 yr every 69.1 yr \citep{Rodriguez2016,Lipunov2016}, and Gaia17bpp dimmed by 4.5 mag for more than 6.5 yr \citep{Tzanidakis2023}.

Around young and main-sequence stars, four well-studied events last from 24 to about 500 days. The 16 Myr old star J1407 showed a complex series of eclipses over 56 days in 2007, which \citet{Mamajek2012} attribute to a ring system around a low-mass companion and \citet{Kenworthy2015} model as rings around a substellar companion. The pre-main-sequence binary KH~15D is eclipsed for about half of each 48.35 day orbit by the edge of an inclined, precessing circumbinary disk \citep{Kearns1998,Winn2004,Chiang2004}. ASASSN-21qj, a Sun-like star of about 300 Myr, dimmed for about 500 days, 2.5 yr after an infrared brightening that \citet{Kenworthy2023} interpret as the afterglow of a planetary collision. ASASSN-24fw, an F star, dimmed by 4.1 mag for about 8 months in 2024--2025 \citep{ForesToribio2025,Zakamska2026,Shah2026}, and possible earlier occultations in 1937 and 1981, found in DASCH data, suggest a period of 43.8 yr \citep{Nair2024,ForesToribio2025,Zakamska2026}.

Modern surveys cover one to three decades, which limits them to events shorter than their baselines and to systems that were active during them. Within these baselines, \citet{Tzanidakis2025} identified 81 candidate dipper stars, with dimmings lasting days to years, among 63 million FGK main-sequence stars observed by the Zwicky Transient Facility (ZTF), and \citet{ForesToribio2025} found 46 further systems in a survey of occultation events. \citet{JoHantgen2026} classified 11 dipper stars among 5.1 million sources with $13<g<14$. Photographic plate archives extend the baseline to a century. The Digital Access to a Sky Century @ Harvard (DASCH) project has scanned and calibrated the Harvard College Observatory plate collection \citep{Grindlay2009,Grindlay2012,Simcoe2006,Laycock2010,Tang2013}. DASCH light curves have revealed decades-long variability in K giants \citep{Tang2010}, a 5 yr dust accretion event in the binary KU~Cyg around 1900 \citep{Tang2011}, and the 1942--1945 eclipse of TYC~2505-672-1 \citep{Rodriguez2016}. \citet{Schaefer2016} used DASCH light curves to claim, and \citet{Hippke2016} to dispute, a century-long dimming of KIC~8462852. Except for \citet{Tang2010}, these studies examined known or preselected objects. To our knowledge, no systematic search of the DASCH archive for completed, years-long dimmings of otherwise steady stars has been published. Such a search can find systems whose occultations ended before modern surveys began, and it can measure how often such events occur.

In this paper, we present such a search of 218,695 stars and its one discovery, a dimming of YZ Cephei (YZ Cep) from 1924 to 1941. YZ Cep entered the variable-star literature when \citet{Ross1926} found it faint on a 1925 Yerkes plate, during the dimming reported here. The General Catalogue of Variable Stars lists it, from its variability, as an irregular variable with a possible T~Tauri classification \citep{Samus2017}. The Spitzer Infrared Array Camera candidate young stellar object catalog (SPICY) lists it, from its infrared colors, as a young-star candidate \citep{Kuhn2021}. \citet{CruzSaenzdeMiera2014} found a warm infrared excess in data from the Wide-field Infrared Survey Explorer \citep[WISE;][]{Wright2010} and fit it with a 442 K blackbody carrying a fraction $1.25\times10^{-2}$ of the stellar luminosity, the hottest disk in their sample of Sun-like stars. They describe YZ Cep as a T~Tauri star, following \citet{Kardopolov1987}. Our goals are to measure the completeness of the search, to test whether the dimming is real, to test these youth classifications by determining the age of the host star, and to estimate how often such dimmings occur.

In Section~\ref{sec:sample}, we present our sample selection. In Section~\ref{sec:obs}, we present the DASCH photometry, plates of YZ Cep from other archives, and the spectra, catalog data, and modern photometry of YZ Cep. In Section~\ref{sec:analysis}, we present the search pipeline and its completeness tests, our measurements of the YZ Cep light curve and our tests for photometric artifacts, and our fits for the properties of the host star. In Section~\ref{sec:results}, we present the yield and completeness of the search, the 1924--1941 dimming of YZ Cep and the results of our tests for photometric artifacts, the properties and age of YZ Cep, its present-day photometry and astrometry, and the occurrence rate. In Section~\ref{sec:discussion}, we interpret the dimming and its host star, discuss its possible causes, discuss the limits of the occurrence rate, and compare the dimming with other long dimming events. In Section~\ref{sec:conclusions}, we present our conclusions and future work.

\section{Sample Selection} \label{sec:sample}

\begin{figure*}[ht!]
\plotone{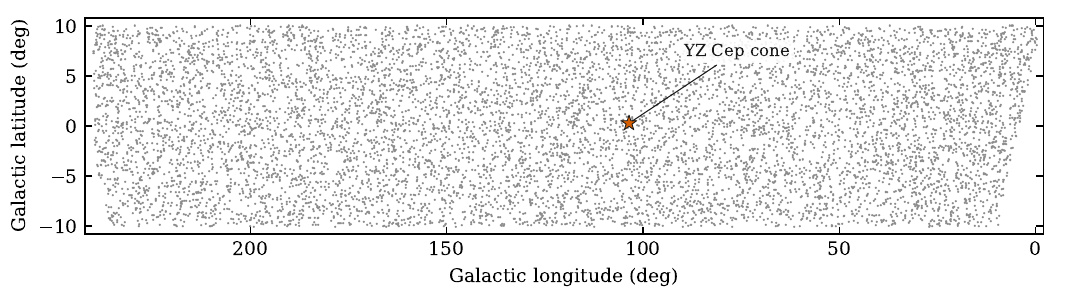}
\caption{The 9,000 search cones in Galactic coordinates. The horizontal axis is Galactic longitude, increasing to the left, and the vertical axis is Galactic latitude, both in degrees. Each gray point is one cone, and the orange star marks the cone that contains YZ Cep. Cones are absent from the lower right corner and sparse in the lower left corner, where parts of the field lie south of $\delta=-25\arcdeg$. See Section~\ref{sec:sample}.\label{fig:cones}}
\end{figure*}

We placed 9,000 search cones of radius $850\arcsec$ at random within Galactic latitude $|b|<10\arcdeg$ and longitude $0\arcdeg<l<240\arcdeg$ (Figure~\ref{fig:cones}). We stratified the cones into 24 cells, three bands in $|b|$ (0\arcdeg--3\arcdeg, 3\arcdeg--6\arcdeg, and 6\arcdeg--10\arcdeg) by eight sectors of $30\arcdeg$ in $l$, with the number of cones in each cell proportional to its solid angle. We rejected and redrew cones south of $\delta=-25\arcdeg$. Because each cell kept its allotted number of cones, this raised the cone density north of that limit in the five cells that extend south of it.

In each cone we selected stars of the American Association of Variable Star Observers (AAVSO) Photometric All-Sky Survey \citep[APASS;][]{Henden2016,Henden2018} with $10.0<B<13.5$ and at least 800 DASCH catalog matches. We fit a straight line to the logarithm of the number of catalog matches as a function of $B$ across these stars, ranked the stars from the most negative to the most positive residual, so that stars with fewer detections than their magnitude predicts came first, and downloaded light curves in that order until at least 45 stars had at least 700 usable measurements (Section~\ref{sec:cleaning}). Because downloads ran in parallel, capped cones hold 45--47 targets. This cap truncated the ranked list in 2,049 cones (22.8\%), so in those cones the ranking decided which stars became targets. The cone that contains YZ Cep was not capped. All downloaded light curves with at least 400 usable points also served as comparison stars. The search is blind in that it did not preselect known variables or stars with infrared excess. The sample contains 267,508 target light curves of 218,695 unique stars, because some stars fall in up to five overlapping cones.

\section{Observations} \label{sec:obs}

In Section~\ref{sec:dasch}, we present the DASCH photographic photometry used for the search and for YZ Cep. In Section~\ref{sec:otherplates}, we present plates of YZ Cep from two other archives. In Section~\ref{sec:spectra}, we present spectra of YZ Cep, in Section~\ref{sec:catalogs} the catalog data we used, and in Section~\ref{sec:modern} modern time-series photometry of YZ Cep.

\subsection{DASCH Photographic Photometry} \label{sec:dasch}

We used DASCH Data Release 7 (\url{https://dasch.cfa.harvard.edu/dr7/}) through its public application programming interface, with the client functions of the daschlab package \citep{Williams2024}. DASCH calibrates its photographic magnitudes against the $B$ band of APASS Data Release 8 with the pipeline of \citet{Laycock2010} and \citet{Tang2013}. We call them $B$ magnitudes below. DASCH plate series designate telescopes and cameras, not photometric bands. Each measurement carries quality flags (\texttt{AFLAGS}), which we use in Section~\ref{sec:cleaning}.

We downloaded the light curves of the sample during the search, on 2026 August 5--7, and omitted the 356 light curves (0.1\%) that failed to download. DASCH covers the median target from 1890 to 1990, and the median span of its usable points (Section~\ref{sec:cleaning}) is 99.8 yr. The median span includes the gap in Harvard plate taking from about 1953 to 1968.

DASCH holds 6,333 exposures of YZ Cep (Gaia DR3 2198490988845341184; R.A. = 22:18:01.22, Decl. = +57:17:17.2, ICRS at epoch J2000.0) on 6,326 plates from 1887.9 to 1989.9, from 30 plate series, with 2,675 detections. DASCH has no observations of YZ Cep between 1954.98 and 1962.51. In Table~\ref{tab:platelog}, we list the 15 plate series with photometry of YZ Cep from 1924.30 to 1941.00, the interval we use for the dimming (Section~\ref{sec:lcmeasure}), with their telescopes, apertures, numbers of exposures and detections, date ranges, exposure times, and median limiting magnitudes.

\begin{deluxetable*}{lllrrrlll}
\tabletypesize{\footnotesize}
\tablewidth{0pt}
\tablecaption{DASCH Plate Series with Photometry of YZ Cep from 1924.30 to 1941.00 \label{tab:platelog}}
\tablehead{
\colhead{Series} & \colhead{Telescope} & \colhead{Aperture} & \colhead{$N_{\rm exp}$} & \colhead{$N_{\rm det}$} & \colhead{$N_{\rm clean}$} & \colhead{Dates} & \colhead{Exposure} & \colhead{Median limit} \\
\colhead{} & \colhead{} & \colhead{(m)} & \colhead{} & \colhead{} & \colhead{} & \colhead{} & \colhead{(min)} & \colhead{(mag)}}
\startdata
ac & 1.5 inch Cooke Lenses & 0.038 & 658 & 195 & 98 & 1924 Jun--1940 Dec & 5--223 & 12.47 \\
ai & Meteor Patrol cameras & 0.038 & 645 & 38 & 11 & 1924 Jul--1940 Dec & 10--184 & 11.75 \\
rh & 3 inch Ross Fecker & 0.075 & 219 & 129 & 72 & 1928 Jul--1940 Oct & 4--209 & 13.39 \\
fa & 1.5 inch Ross Xpress & 0.038 & 198 & 2 & 0 & 1936 Aug--1940 Dec & 16--91 & 11.42 \\
ay & 2.6 inch Zeiss Tessar & 0.066 & 136 & 17 & 1 & 1924 Apr--1927 Dec & 41--219 & 12.23 \\
i & 8 inch Draper Doublet & 0.20 & 134 & 111 & 50 & 1924 Jul--1937 Sep & 5--98 & 13.46 \\
ca & 2.5 inch Cooke Lens & 0.064 & 64 & 9 & 3 & 1935 Jul--1936 Oct & 35--97 & 12.34 \\
bm & 3 inch Ross & 0.075 & 62 & 41 & 21 & 1937 Jul--1940 Nov & 51--86 & 13.48 \\
rl & 4 inch Ross Lundin & 0.10 & 60 & 32 & 19 & 1936 Sep--1940 Dec & 5--83 & 13.31 \\
md & 4 inch Cooke Lens & 0.10 & 52 & 46 & 41 & 1924 Oct--1940 Sep & 20--181 & 14.60 \\
mc & 16 inch Metcalf Doublet & 0.40 & 45 & 45 & 35 & 1924 Nov--1939 Jul & 5--180 & 15.70 \\
ma & 12 inch Metcalf Doublet & 0.30 & 16 & 16 & 9 & 1928 Jul--1936 Jul & 8--60 & 13.21 \\
mb & 4 inch Cooke, 6 inch, or 3 inch Ross Lundin\tablenotemark{a} & 0.10 & 15 & 5 & 4 & 1929 Jul--1931 Sep & 8--60 & 12.85 \\
er & 3 inch Elmer Ross & 0.076 & 4 & 1 & 0 & 1938 Oct--1940 Oct & 45--60 & 12.67 \\
ir & 8 inch Ross Lundin & 0.20 & 3 & 3 & 1 & 1935 Sep--1939 Sep & 5--90 & 13.94
\enddata
\tablecomments{Telescope names and apertures are from the daschlab series table. $N_{\rm exp}$: exposures with DASCH DR7 photometry rows; $N_{\rm det}$: detections of YZ Cep; $N_{\rm clean}$: clean detections (Section~\ref{sec:lcmeasure}). The median limiting magnitude is over all exposures of the series in the interval. The series total 2,311 exposures, 690 detections, and 365 clean detections.}
\tablenotetext{a}{The telescope depends on the plate number.}
\end{deluxetable*}

\subsection{Other Plate Archives} \label{sec:otherplates}

The Archives of Photographic PLates for Astronomical USE \citep[APPLAUSE;][]{Enke2024,APPLAUSE2022} hold 257 measurements of YZ Cep on 198 plates from 1922.8 to 1973.8, from Hamburg, Bamberg, Tartu, and Tautenburg observatories. A plate can carry more than one measurement, because APPLAUSE digitized many plates twice and some plates hold more than one exposure. From 1924 August to 1939 April, 18 measurements on 9 plates come from Hamburg Observatory. They are from the Lippert Astrograph, which also took plates of YZ Cep before and after the dimming, and, in 1929, from two other Hamburg telescopes. APPLAUSE records the emulsions of these plates but no filters. The 1922 Lippert plates used Agfa Isorapid emulsion, and the 1938--1941 Lippert plates used Agfa Astro Z. From 1930 October to 1938 December, 13 measurements on 13 plates come from the Bamberg Northern Sky Patrol. The APPLAUSE archives use calibrations separate from those of DASCH.

\citet{Ross1926} listed YZ Cep as new variable No.~92 after comparing a 1904 September plate by Barnard with his own plate of 1925 November 8, both taken at Yerkes Observatory. \citet{Osborn2011} re-estimated the star's brightness on these plates by eye against comparison stars with catalog magnitudes and found $B=12.1$ in 1904 and $B=14.0$ in 1925, with uncertainties of 0.2 mag. Their Table 1 lists No.~92 as ``RZ Cep'', a misprint. Ross's position for No.~92 is that of YZ Cep.

\subsection{Spectroscopy} \label{sec:spectra}

\citet{Herbig1960} classified YZ Cep as G0V from two Lick spectrograms taken in 1945 and 1956, after the dimming, and listed it among variables then classed with RW~Aurigae. The medium-resolution survey of the Large Sky Area Multi-Object Fiber Spectroscopic Telescope \citep[LAMOST;][]{Cui2012,Zhao2012,Liu2020} observed YZ Cep on 2018 November 17. Three pipelines give effective temperatures from this spectrum: 6003 K from the LAMOST Stellar Parameter Pipeline \citep[LASP;][]{Wu2011,Luo2015,Luo2026}, 5787 K from the LAMOST neural-network pipeline \citep{Luo2022}, and 5835 K from Cycle-StarNet \citep{Wang2023}. The Sloan Digital Sky Survey V \citep[SDSS-V;][]{Kollmeier2026,SDSSCollaboration2025} observed YZ Cep on 2022 November 12 with the Apache Point Observatory Galactic Evolution Experiment (APOGEE) spectrograph \citep{Majewski2017,Wilson2019} on the Sloan 2.5 m telescope \citep{Gunn2006}. The APOGEE Stellar Parameter and Chemical Abundances Pipeline \citep[ASPCAP;][]{GarciaPerez2016,Meszaros2025} gives $T_{\rm eff}=5889$ K, $[{\rm M/H}]=-0.057$, and $\log g=4.339\pm0.033$ for this spectrum. This fit converged near the 6000 K upper edge of the ASPCAP model grid and carries the corresponding warning flag. The three LAMOST pipelines give metallicities of $-0.129$ (LASP, [Fe/H]), $-0.084$ (neural network, [M/H]), and $-0.135$ (Cycle-StarNet, [Fe/H]) and surface gravities of 4.44, 4.19, and 4.07.

\subsection{Catalog Data} \label{sec:catalogs}

We used astrometry and photometry from Gaia Data Release 3 \citep[DR3;][]{GaiaCollaboration2016,GaiaCollaboration2023,Lindegren2021,Riello2021}, including the renormalized unit weight error (RUWE), the astrometric excess noise, and the percentage of observations in which the image-parameter determination finds more than one peak (\texttt{ipd\_frac\_multi\_peak}); the Gaia DR3 astrophysical parameters \citep{Creevey2023,Lanzafame2023} and non-single-star catalog \citep{GaiaCollaboration2023b}; and the parallax from Gaia Data Release 2 \citep[DR2;][]{GaiaCollaboration2018,Lindegren2018}. We also used $J$ and $K_s$ magnitudes from the Two Micron All Sky Survey \citep[2MASS;][]{Skrutskie2006,IRSA_2MASS_PSC}, APASS $B$ magnitudes, the R\"ontgensatellit (ROSAT) All-Sky Survey catalogs \citep{Voges1999,Boller2016}, the X-ray Multi-Mirror Mission (XMM-Newton) Slew Survey catalog \citep{Saxton2008}, and the young-group membership lists of \citet{Kerr2021}.

\subsection{Modern Time-Series Photometry} \label{sec:modern}

We used $V$-band photometry of YZ Cep from the All-Sky Automated Survey for Supernovae \citep[ASAS-SN;][]{Shappee2014,Kochanek2017,Hart2023} (212 points, 2014 December to 2018 November) and $g$-band photometry from the same survey (533 points, 2018 May to 2025 June). We used $V$-band photometry from the Optical Monitoring Camera \citep[OMC;][]{MasHesse2003,AlfonsoGarzon2012} on the International Gamma-Ray Astrophysics Laboratory (INTEGRAL), 657 measurements on 102 nights from 2003 April to 2024 August. We used full-frame images of the Transiting Exoplanet Survey Satellite \citep[TESS;][]{Ricker2015} from Sectors 16 and 17 (2019, 1800 s cadence), 56 and 57 (2022, 200 s), and 76, 77, 83, and 84 (2024, 200 s), through light curves from the Quick-Look Pipeline \citep[QLP;][]{Huang2020a,Huang2020b,Kunimoto2021,Kunimoto2022,MAST_QLP} and our own photometry of image cutouts \citep{Brasseur2019}.

\section{Analysis} \label{sec:analysis}

In Section~\ref{sec:cleaning}, we describe how we cleaned the light curves and selected host stars. In Section~\ref{sec:detection}, we describe how the pipeline detected candidate dimmings, and in Section~\ref{sec:vetting}, how we vetted and reviewed them. In Section~\ref{sec:completeness}, we describe the injection tests that measure the completeness of the search. In Section~\ref{sec:lcmeasure}, we describe our measurements of the YZ Cep light curve and of the plates from other archives, and in Section~\ref{sec:artifactmethods}, the design of our tests for photometric artifacts. In Section~\ref{sec:properties}, we describe how we derived the properties and age of YZ Cep, and in Section~\ref{sec:modernanalysis}, how we measured dips in its modern photometry. In Section~\ref{sec:ratemethod}, we describe how we estimated the occurrence rate.

\subsection{Light-Curve Cleaning and Host Selection} \label{sec:cleaning}

Before any analysis we removed measurements whose DASCH quality flags (\texttt{AFLAGS}) mark a high background, large isophotal or local-smoothing scatter, a magnitude close to the plate limit, or a spatial bin whose astrometric residual is unmeasured (bit mask \texttt{0xB840}). We call the remaining measurements usable. A second set of flags marks uncertain dates, multiple-exposure and other blends, the Pickering wedge, and suspected plate defects (bit mask \texttt{0xF700600}). These flags served only as evidence in the vetting step, because in two pilot fields, removing those measurements outright would have left 23\% of the stars with fewer than 700 measurements.

We required each target to have at least 700 usable points spanning at least 40 yr, fewer than 1\% of points more than 2 mag brighter than its median (to reject blends), and fewer than 5\% of points more than 0.7 mag brighter than its median (to reject bright episodes). We also required a 20th-percentile magnitude within 1.5 mag of its APASS magnitude and short-timescale scatter of at most 0.35 mag. We measured that scatter as $1.4826$ times the median absolute deviation of the residuals from a running median over $\pm1$ yr. We call the stars that passed hosts.

\subsection{Detection of Candidate Dimmings} \label{sec:detection}

The pipeline searched each light curve in two modes. The fast mode slid windows of 0.6, 1.0, and 1.5 yr across the light curve and computed the depth $S$, the median of the points in the window minus the median of the points in two flanking intervals. These intervals extend from 0.75 window lengths to the larger of 2 yr and 1.5 window lengths on either side of the window center. A window counted only if it held at least 8 points from at least 5 nights spanning at least 0.16 yr, and if at least 70\% of its plates reached 0.5 mag fainter than the star's median. The pipeline flagged a window when $S$ exceeded both 0.8 mag and the 99.9th percentile of the star's own $S$ values. It merged flagged windows within one window length into a candidate if the deepest window reached 0.85 mag and the median of all points in the merged interval lay at least 0.4 mag, and at least half the depth, below the star's median. The slow mode binned the light curve in 5 yr bins on a fixed grid starting in 1888 and subtracted the median profile of all comparison stars in the cone. It flagged stars with at least five valid bins (5 yr bins holding at least 30 usable measurements) whose profile had a range of at least 0.8 mag and of at least 3.3 times the star's short-timescale scatter. The faintest bin had to lie at least 0.4 mag below the star's median and could not be the first or last bin of the grid. The pipeline labeled a slow-mode candidate a ``dip'' if the bins on both sides of its faintest bin, one or two bins away, were at least 0.5 mag brighter, and ``secular'' otherwise.

\subsection{Vetting and Visual Review} \label{sec:vetting}

Automated vetoes rejected candidates in which more than 80\% of the window measurements, or more than 85\% of the faint measurements that define the dip, carry flags for plate defects or blends (defect-dominated windows). They also rejected candidates in which one plate series had at least 70\% of its window measurements more than half the depth below the baseline while another series, observing during an overlapping interval of at least 0.1 yr, had at most 15\% (contradicting series). The remaining vetoes rejected candidates in which the faint series was also faint outside the window (series offsets), candidates with more than 3\% of points at the dip level outside the window (faint blends), and candidates in which two or more comparison stars, or the median comparison star, dipped in the same window (plate-batch systematics). The pipeline flagged candidates that passed the vetoes as high priority, or placed them on a review list if they were shallower than 1.2 mag, secular in shape, or supported by fewer than 10 points, fewer than 5 nights, or a single plate series. It also placed on the review list candidates that failed one of three tests of internal consistency. A candidate failed when the brightest measurement in the core of the window lay less than half the depth below the baseline, when the window's plates were too shallow to record the full depth, or when fewer than half of the window measurements lay more than half the depth below the baseline. The review list also took candidates that lay within $120\arcsec$ of an APASS star at least 3 mag brighter (within $300\arcsec$ for 4.5 mag and $700\arcsec$ for 6 mag).

We inspected review-list candidates by eye while the search ran. Near the end of the search, we triaged the 44 stars then on the review list. We set aside, without inspection, candidates centered on the 5 yr bins in which slow-mode candidates pile up (1895.5, 1925.5, 1930.5, 1955.5, and 1970.5; Section~\ref{sec:yield}) or on the 1900.5 bin that trails the 1895.5 pile-up, and single-series candidates centered in 1953.0--1954.5, just before the gap in Harvard plate taking. We also set aside, without inspection, candidates whose event did not depress any observing season by at least 0.3 mag, candidates with more than half of their window measurements flagged as defects, and candidates shallower than 1.0 mag. For the stars that the corrected pipeline added to the review list (Section~\ref{sec:completeness}), we set aside candidates centered on the pile-up bins and inspected the rest. We rejected candidates on stars cataloged as variables. We inspected the rest by eye and rejected candidates whose depth came from simultaneous pairs of discrepant points, candidates on dust-enshrouded asymptotic giant branch stars, and candidates whose dimming appeared over the same years in nearby, unrelated stars.

\subsection{Injection-Recovery Tests} \label{sec:completeness}

We measured completeness by injecting symmetric trapezoidal dimmings (linear ramps of 0.35 times the duration and a flat bottom of 0.30 times the duration) into real light curves and running the full pipeline. During the search, we injected dimmings into every sixth target light curve in each cone. The 42,877 of these light curves that passed the cuts of Section~\ref{sec:cleaning} each received one dimming of each of the three short types in Table~\ref{tab:completeness}, in separate runs, with start times drawn from the light curve's epochs outside 1949.0--1971.5. A separate test injected 375 dimmings lasting 12--20 yr. For this test, we drew 25 cones at random from those archived on 2026 August 6, took three hosts in each, and injected one dimming of each of the five long types in Table~\ref{tab:completeness} into each host. The start times were uniform between 2 yr after the first measurement and 5 yr plus the duration before the last. The pipeline that ran the search, which we call the search pipeline, used a defect-veto window 2.25 yr wide for slow-mode candidates. The corrected pipeline used the candidate's own 5 yr bin as the window and took the baseline from bands 0.5--5 yr beyond each edge of the bin. We replayed the same 375 injections, with the same hosts and start times, through the corrected pipeline, and then re-ran its vetting on the entire archived sample. These long-injection tests used every downloaded light curve as a comparison star. We counted an injection as recovered when it reached the review list. Section~\ref{sec:ratemethod} adds the triage of Section~\ref{sec:vetting}.

\subsection{Measurements of the YZ Cep Light Curve} \label{sec:lcmeasure}

For YZ Cep we used only detections that pass both flag sets of Section~\ref{sec:cleaning}, which we call clean detections. We defined the normal brightness as the median of the clean detections in 1900.0--1924.3 and 1942.0--1990.0, and the depth of each detection as its difference from the normal brightness. We counted detections and non-detections during the dimming in the interval 1924.30--1941.00, which begins within the gap before the first faint detection and ends after the main recovery (Section~\ref{sec:lightcurve}). We treated a plate on which DASCH reports a local limiting magnitude but no detection of YZ Cep as a non-detection, and its limiting magnitude minus the normal brightness as a lower limit on the depth. Because shallow plates detect the star only in its brighter states, we also computed the median depth on plates whose limiting magnitudes are at least 14.5, fainter than the limit of any non-detection during the dimming. We defined a season as a calendar year and a season median as the median depth of the clean detections in one season. We measured the main recovery relative to comparison stars on two plates of one series.

To test for changes within days, we used only clean detections on plates with limiting magnitudes of at least 13.4 and took the median depth of each night. We selected consecutive such nights at most 6 days apart in which the star was less than 0.54 mag below normal on one night and at least 1.2 mag below normal on the other. We measured each change relative to comparison stars on the same plates. We compared each change with the quadrature sum of the DASCH uncertainties of the two nights, taking for each night the largest uncertainty of its plates. We also compared it with the scatter of night-to-night changes of APASS stars with $B=13.2$--13.6, near the faint state of YZ Cep, on the same plates. Because we chose these pairs after inspecting the light curve, we also scanned all consecutive pairs of plates from the same series taken within 1.2 days of each other, in YZ Cep and in 18 nearby field stars of similar normal brightness. This scan compares raw magnitude changes and does not weight them by photometric error, which is larger when the star is faint.

For the APPLAUSE plates, we measured depths from the normal level of the Hamburg Lippert Astrograph. This telescope recorded YZ Cep at a median of 12.24 mag in the APPLAUSE natural (plate-system) magnitudes in 1922 October and at 12.20--12.21 mag on 1941 October 24. We adopted 12.232, the median of these 22 measurements on 10 plates, as the Lippert normal level. The measurements that set this level have errors of 0.29--0.47 mag each.

For the Bamberg plates, we measured depths relative to comparison stars on the same plate. We took the 80 Gaia DR3 stars nearest to YZ Cep with $G=10.6$--12.4, $G_{\rm BP}-G_{\rm RP}=0.55$--1.20, a RUWE below 1.4, and no variability flag, all within $0\fdg65$. We kept the 62 with at least 20 unflagged detections on Bamberg plates outside 1924--1941. We set the normal level of each star, and of YZ Cep, as the median of these detections, and on each plate we subtracted the median offset of the unflagged comparison-star detections from the offset of YZ Cep. On the 115 plates outside the dimming, this difference has a scatter of 0.14 mag (1.4826 times the median absolute deviation).

\subsection{Design of the Artifact Tests} \label{sec:artifactmethods}

We tested the dimming for photometric artifacts in five ways. First, we compared YZ Cep with 13 APASS stars in its field within 0.35 mag of its color and 0.75 mag of its brightness. On every plate with at least three of these stars, we subtracted the median residual of the comparison stars from YZ Cep's residual. This test used the first flag set only, and we repeated it with the clean detections. Second, we compared the median magnitudes before (1900.0--1924.30), during (1924.30--1941.00), and after (1942.0--1990.0) the dimming from two series that recorded YZ Cep in all three intervals, the 1.5 inch Cooke lenses (series ac) and the 16 inch Metcalf doublet (series mc). Third, we measured the median offsets of the 18 nearest field stars of similar brightness during 1924.3--1941.0 and in the 5 yr bins centered on 1925.5 and 1930.5, two of the bins in which slow-mode candidates pile up across the survey (Section~\ref{sec:yield}). Fourth, we compared the median ellipticity, the median image width relative to the series median, and the fraction of detections flagged as plate defects or blends before, during, and after the dimming. Fifth, we searched Gaia DR3 for sources within $25\arcsec$ and $90\arcsec$ of YZ Cep and computed their brightness relative to YZ Cep in the Gaia $G$ and blue-photometer $G_{\rm BP}$ bands.

\subsection{Stellar Properties and Age} \label{sec:properties}

We computed the distance as the inverse of the Gaia DR3 parallax, without a zero-point correction. For the effective temperature, we adopted the mean of the four pipeline values of Section~\ref{sec:spectra}, with an uncertainty of 100 K. For the metallicity, we adopted the mean of the four pipeline values, with an uncertainty of 0.07 dex, about twice their scatter. For the surface gravity, we adopted the ASPCAP value, with its uncertainty enlarged from 0.033 to 0.12 dex to allow for systematic errors, including those of a fit near the grid edge.

We fit the star's spectroscopic parameters, its Gaia $G$ and 2MASS $K_s$ magnitudes with the distance marginalized, its $J-K_s$ color, and its blue-minus-red photometer color $G_{\rm BP}-G_{\rm RP}$ to isochrones. We gave the $G_{\rm BP}-G_{\rm RP}$ color an uncertainty of 0.10 mag, because the corrected BP/RP flux excess of the source lies 24.9$\sigma$ above zero \citep{Riello2021}. With our own code, we evaluated the likelihood at every point of each isochrone grid. We used priors uniform in age and metallicity over the grid points, weights from the initial mass function \citep{Kroupa2001}, and a half-normal prior on the $V$-band extinction $A_V$ ($\sigma=0.25$ mag, truncated at 0.6 mag). To include systematic effects, we ran eight fits, which combine two isochrone grids, two parallaxes, and two models of the light. The grids are the PAdova and TRieste Stellar Evolution Code (PARSEC v1.2S, \citealt{Bressan2012}) and the Modules for Experiments in Stellar Astrophysics (MESA) Isochrones and Stellar Tracks (MIST v1.2, \citealt{Choi2016,Dotter2016}). The parallaxes are those of Gaia DR3 (3.926 mas) and Gaia DR2 (4.265 mas), with uncertainties inflated to 0.12 and 0.15 mas, because the RUWE of 1.615 and the 3.2$\sigma$ difference between the two parallaxes indicate errors larger than the formal ones. The models of the light are a single star and the primary plus a coeval 0.45--0.57 $M_\odot$ companion, an early M dwarf, which tests the effect of unresolved light from a companion. We combined the eight fits with equal weights. The MIST grid we used spans 4--13 Gyr, so the MIST fits cannot return ages below 4 Gyr. The PARSEC grid spans 0.5--13.25 Gyr. We used only main-sequence and subgiant models, because the lithium line and the absence of H$\alpha$ emission exclude a pre-main-sequence star (Section~\ref{sec:host}). To test the sensitivity of the age to individual inputs, we repeated the PARSEC fit with the DR3 parallax and single-star light without the surface gravity, the $G_{\rm BP}-G_{\rm RP}$ color, or the $K_s$ magnitude.

To test for youth, we measured the equivalent width of the \ion{Li}{1} 6708 \AA\ line in the LAMOST spectrum (resolving power about 7500) by integrating over $\pm0.75$ \AA\ around the line. Because the continuum is hard to place among the many lines of this region, we report the range given by a median continuum and by an upper-envelope continuum. We estimated the contribution of the \ion{Fe}{1} 6707.4 \AA\ blend as $20(B-V)_0-3$ m\AA\ \citep{Soderblom1993}, or 9 m\AA\ for $(B-V)_0=0.61$ at 5880 K \citep{Pecaut2013}. We compared the lithium-only width with the lithium abundances of solar-type stars in open clusters of known age \citep{Sestito2005}. We inspected H$\alpha$ in the LAMOST spectrum and in the Gaia DR3 astrophysical parameters. We derived an X-ray flux limit in the 0.1--2.4 keV band from the second ROSAT All-Sky Survey source catalog \citep{Boller2016}. We took the count rate of the faintest of the four catalog sources within $0\fdg6$ of YZ Cep as the detection limit. We converted it to flux with an energy conversion factor of about $1\times10^{-11}$ erg cm$^{-2}$ per count, appropriate for coronal emission \citep{Fleming1995}. We searched the TESS and ASAS-SN light curves for a rotation period, and we measured detection limits with sinusoids injected into five TESS sectors after detrending, which makes the limits at periods of several days optimistic. We computed the space motion relative to the local standard of rest with the solar motion of \citet{Schonrich2010}. To limit the light of a companion, we fit the APOGEE spectrum with a matched filter for a cool (3900--4200 K) companion at the radial velocity of the primary. We calibrated its false-positive rate and detection efficiency by injection into the spectra of 100 comparison stars with similar spectroscopic parameters.

\subsection{Dip Measurements in Modern Photometry} \label{sec:modernanalysis}

In the ASAS-SN $V$-band light curve, we measured the depth of the 2015 November dip relative to the median of the points in three baseline windows. These windows are the 30 days before the dip, the 60 days before 2015 November 1, and all points before the dip. For the OMC, we measured the depth relative to the median of all other OMC measurements from 2003 to 2024. In the TESS light curves from QLP, we smoothed the photometry with a 6 hr running median and searched for dips more than 3\% below the baseline and lasting at least 3.6 hr. We applied the same search to ten comparison stars on the same detectors.

\subsection{Occurrence-Rate Estimator} \label{sec:ratemethod}

We estimated the rate of such dimmings as
\begin{equation}
R=\frac{1}{N_{\rm host}\,C}, \label{eq:rate}
\end{equation}
where $N_{\rm host}$ is the number of hosts, each covered for about a century, and $C$ is the completeness for 1.0--2.5 mag dimmings lasting 12--20 yr. For each of the five long injection types, we took $C$ as the fraction of the 75 injections that reached the review list with at least one candidate not centered on a pile-up bin or on the 1900.5 bin (Section~\ref{sec:vetting}). The range of $C$ spans the five types. $C$ does not include the 1.0 mag cut, which we applied after we had identified YZ Cep. With that cut, $C$ would be 0.24--0.39. We computed a 95\% Poisson interval for a single event. We tested the sensitivity of $R$ to counting all targets instead of the hosts and to counting only the part of each light curve in which a 17 yr event fits entirely, or the narrower window used for the injections.

\section{Results} \label{sec:results}

In Section~\ref{sec:yield}, we present the yield and completeness of the search. In Section~\ref{sec:event}, we present the 1924--1941 dimming of YZ Cep and the results of our tests for photometric artifacts. In Section~\ref{sec:host}, we present the properties and age of YZ Cep, in Section~\ref{sec:today} its present-day photometry and astrometry, and in Section~\ref{sec:rate} the occurrence rate.

\subsection{Search Yield and Completeness} \label{sec:yield}

Of the 218,695 stars, 196,180 passed the cuts of Section~\ref{sec:cleaning} and became hosts, while 15,477 failed the bright-episode cut, 6,171 the blend cut, 537 the catalog cut, 329 the scatter cut, and 1 the span cut.

\begin{figure*}[ht!]
\plotone{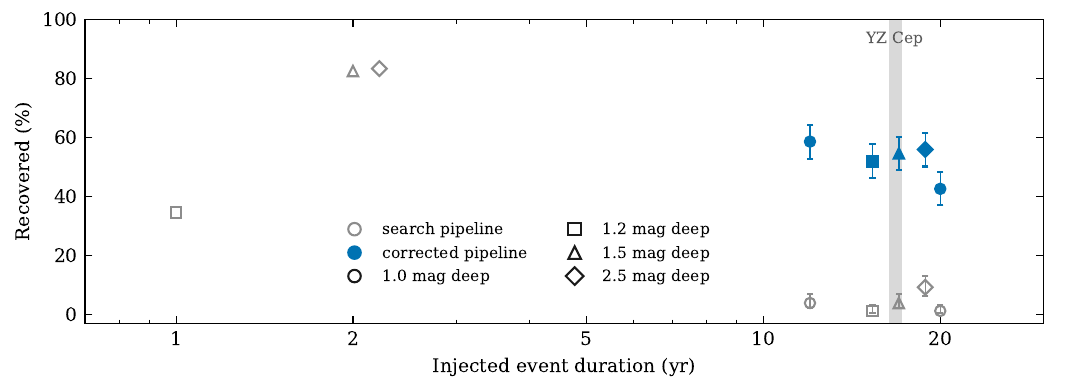}
\caption{Fraction of injected dimmings that reached the review list. The horizontal axis is the injected duration in years, on a logarithmic scale, and the vertical axis is the percentage recovered. Open gray symbols show the search pipeline, filled blue symbols show the corrected pipeline, and symbol shape gives the injected depth. Points that share a duration are shifted for clarity, the 1.2 mag points by $-10\%$ and the 2.5 mag points by $+10\%$ in duration. Error bars are 68\% binomial intervals. Those for the three short-event points, based on 42,877 injections each, are smaller than the symbols. The shaded band spans 16.35--17.20 yr, the duration of the YZ Cep dimming without and with its tail (Section~\ref{sec:lightcurve}). See Sections~\ref{sec:completeness} and \ref{sec:yield}.\label{fig:completeness}}
\end{figure*}

In Table~\ref{tab:completeness}, we list the fraction of injected dimmings that reached the review list for each injected depth and duration, and in Figure~\ref{fig:completeness}, we plot these fractions against the injected duration. During the search, the pipeline recovered 83\% of the injected 1.5 and 2.5 mag dimmings lasting 2 yr. The search pipeline recovered 1\%--9\% of the 375 long injections. In 245 of the 250 long injections that it detected and then rejected, the defect veto rejected the candidate because both its 2.25 yr window and the baseline bands around it lay inside the injected dimming. The corrected pipeline recovered 43\%--59\% of the long injections and lost none of the injections that the search pipeline recovered.

\begin{deluxetable}{cccccc}
\tablewidth{0pt}
\tablecaption{Injection-Recovery Results \label{tab:completeness}}
\tablehead{
\colhead{Depth} & \colhead{Duration} & \colhead{$N$} & \multicolumn{3}{c}{Recovered (\%)} \\
\colhead{(mag)} & \colhead{(yr)} & \colhead{} & \colhead{Search} & \colhead{Corrected} & \colhead{Corrected, triaged}}
\startdata
1.2 & 1 & 42,877 & 34.7 & \nodata & \nodata \\
1.5 & 2 & 42,877 & 82.5 & \nodata & \nodata \\
2.5 & 2 & 42,877 & 83.4 & \nodata & \nodata \\
1.0 & 12 & 75 & 4.0 & 58.7 & 40.0 \\
1.2 & 17 & 75 & 1.3 & 52.0 & 37.3 \\
1.5 & 17 & 75 & 4.0 & 54.7 & 40.0 \\
2.5 & 17 & 75 & 9.3 & 56.0 & 37.3 \\
1.0 & 20 & 75 & 1.3 & 42.7 & 30.7
\enddata
\tablecomments{Fractions of injected dimmings that reached the review list. The first three rows are injections made during the search into 42,877 light curves. The last five rows are the same 375 long injections run through the search pipeline and replayed through the corrected pipeline. The last column excludes injections whose only surviving candidates were centered on a pile-up bin or the 1900.5 bin (Section~\ref{sec:ratemethod}).}
\end{deluxetable}

The search produced 1,674 candidate windows in 857 stars. The automated vetoes rejected 1,615 of them in 822 stars. The most common reasons (counting each star once per reason) were defect-dominated windows (559 stars), series offsets (351), faint blends (211), plate-batch systematics (178), and contradicting series (144). The pipeline flagged no candidate as high priority. The review list held 44 stars. Two of them are the R~Coronae Borealis variables V482~Cyg and GU~Sgr. Every candidate on them came from a single plate series, which kept them off the high-priority list, and we set them aside as known variables. Of the other 41 stars besides YZ Cep, 12 are cataloged variables or other known objects, the triage rules of Section~\ref{sec:vetting} set aside 28, and we rejected the remaining star, APASS J180414.5$-$240537, on inspection. Slow-mode candidates pile up in bins centered on 1970.5 (132 of the 471 slow-mode candidates in the search), 1895.5, 1955.5, 1930.5, and 1925.5. The corrected pipeline added 155 further stars to the review list, all in slow mode. We set aside 131 of them under the pile-up-bin rule. Of the other 24, four lie within $6\arcsec$ of cataloged variables, and we rejected the rest on inspection. Among them, three stars within $6\arcdeg$ of one another dim by 0.8--1.0 mag over the same years, about 1911--1921, the signature of a plate systematic.

We identified YZ Cep on the review list while the search ran. It reached the review list through the slow mode. Its comparison-subtracted 5 yr profile had a range of 0.93 mag. The faintest bin, centered on 1935.5, lay 0.81 mag below the star's median, and the bins centered on 1925.5 and 1930.5 lay 0.78 and 0.80 mag below it. Had either of those bins been the faintest, the pile-up-bin rule would have set the candidate aside. The candidate is also shallower than the 1.0 mag triage cut, which would have set it aside had we not already identified it. The series-offset veto, applied to one plate series, rejected its three fast-mode candidates (depths of 1.07--1.09 mag near 1924.6--1925.1). Because the slow-mode range fell below 1.2 mag and the shape was secular, the pipeline did not flag YZ Cep as high priority, and the corrected pipeline also kept it on the review list. YZ Cep is the only slow-mode candidate in the search centered on 1935.5.

\subsection{The 1924--1941 Dimming of YZ Cep} \label{sec:event}

In Section~\ref{sec:lightcurve}, we present the DASCH light curve of YZ Cep, and in Section~\ref{sec:structure}, its changes within days during the dimming. In Section~\ref{sec:archives}, we present the dimming in the other archives, and in Section~\ref{sec:artifacts}, the results of our tests for photometric artifacts.

\subsubsection{The DASCH Light Curve} \label{sec:lightcurve}

\begin{figure*}[ht!]
\plotone{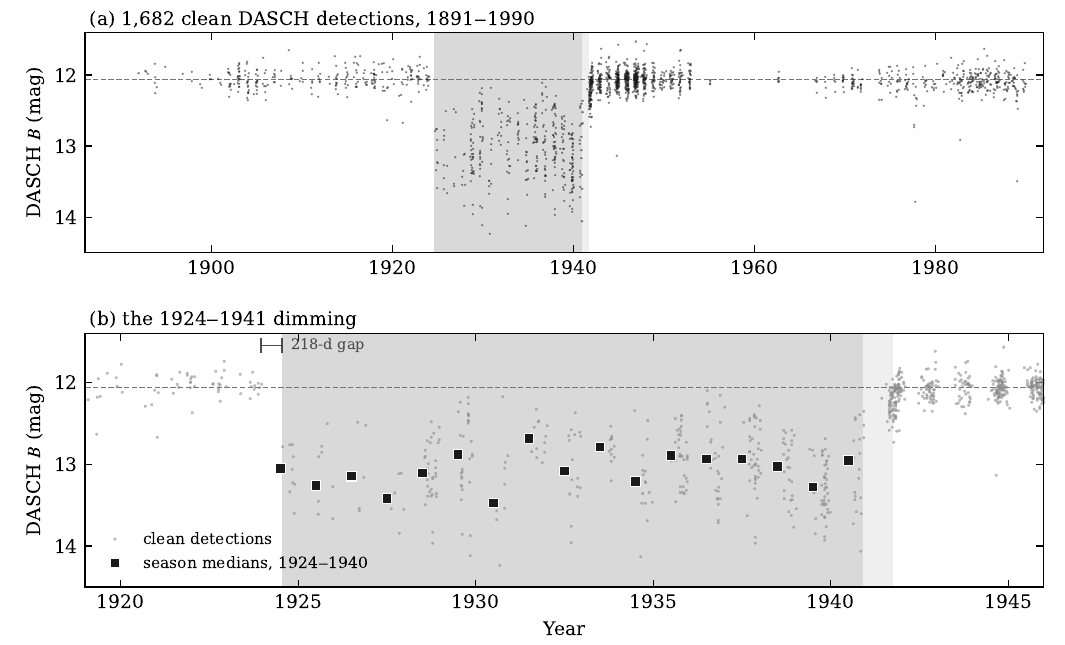}
\caption{DASCH light curve of YZ Cep. In both panels the horizontal axis is the year and the vertical axis is the DASCH $B$ magnitude, with brighter values at the top. (a) All 1,682 clean detections. (b) Clean detections from 1919 to 1946 (dots) and season medians for 1924--1940 (squares; Section~\ref{sec:lcmeasure}). In both panels, the dashed line marks the normal brightness, $B=12.064$, the darker shading spans the first faint detection (1924.55) to the main recovery (1940.90), and the lighter shading marks the tail through 1941.75. Two ticks at the top of panel (b) mark the last normal clean detection (1923 December 15) and the first faint one (1924 July 20), 218 days apart. See Section~\ref{sec:lightcurve}.\label{fig:dasch}}
\end{figure*}

In Figure~\ref{fig:dasch}, we plot the DASCH light curve of YZ Cep, with all clean detections in panel (a) and the dimming in panel (b). Of the 2,675 detections of YZ Cep, 1,682 are clean. They come from 26 series, 13 of which recorded the star during the dimming. The normal brightness is $B=12.064$, from 1,191 clean detections. APASS gives $B=12.040$ for 2010--2013.

The last clean detection at normal brightness is from 1923 December 15 ($B=12.02$), and the first faint one is from 1924 July 20 ($B=12.78$). No clean detection falls in the 218 days between them. A non-detection on 1924 June 27 has a limiting magnitude of 12.76, and flagged detections on 1924 July 8--18 lie at $B=12.6$--13.3. The 365 clean detections from 1924 July 20 through the main recovery on 1940 November 25 have a median depth of 0.947 mag. The median depth rises with the limiting magnitude of the plate, from 0.44 mag on plates with limits of 13.0--13.4 to 1.10 mag on plates with limits of 14.0--14.5. On the plates with limits of at least 14.5, which detected YZ Cep on every exposure, the 170 clean detections have a median depth of 1.10 mag, so the system's median brightness was 36\% of normal. The deepest detection, on 1930 August 27, is 2.156 mag below normal (13.7\% of normal brightness). Of the 1,621 non-detections from 1924.30 to 1941.00, 748 have limiting magnitudes fainter than the normal brightness. Of these, 25 require depths greater than 1.5 mag, 2 require depths greater than 2.0 mag, and none require depths greater than 2.5 mag. The strongest, on a plate of series ac taken 1940 September 6, requires a depth greater than 2.345 mag (less than 11.5\% of normal). YZ Cep was faint in all 17 observing seasons from 1924 through 1940, with season medians from 0.62 mag (1931) to 1.41 mag (1930) below normal and 5--49 clean detections per season.

The main recovery took place between 1940 October 27 and November 25, when the star brightened by 1.26 mag relative to 17 comparison stars on two plates of series ac. Flagged detections on 1940 October 28 and November 10, which we did not use, lie 0.48--0.64 and 1.52 mag below normal. Clean detections from 1941.41 to 1941.75 lie a median $0.21\pm0.04$ mag below normal (43 detections), and those from 1941.78 to 1941.97 lie 0.02 mag below normal. The dimming therefore lasted 16.35 yr from the first faint detection to the main recovery and at least 17.20 yr including the tail. The ingress gap allows up to 0.6 yr more. Outside 1924--1942, 6 of 1,209 clean detections lie more than 0.6 mag below normal. They are single plates or single nights in 1944, 1977, 1982, and 1988.

\subsubsection{Changes within Days} \label{sec:structure}

Six pairs of nights, 0.96--4.06 days apart, show changes of 0.71--1.38 mag relative to comparison stars on the same plates. Four go from near normal to deep and two from deep to near normal, and the three pairs taken 0.96--1.13 days apart change by 0.77--0.95 mag. Four of the six pairs combine plates from different telescopes. Each change is 3.3--9.7 times the quadrature sum of the DASCH uncertainties of its two nights. In the five pairs whose plates detect APASS stars with $B=13.2$--13.6, each change is 4.3--11.7 times the standard deviation of those stars' changes (5--21 stars per pair), and no such star changed by more than 0.41 mag. In the scan of consecutive same-series pairs, the two largest changes in YZ Cep (0.97 and 0.88 mag) exceed the largest and second-largest changes in every field star (at most 0.79 and 0.63 mag), so YZ Cep ranks first of the 19 stars.

\subsubsection{The Dimming in Other Archives} \label{sec:archives}

\begin{figure*}[ht!]
\plotone{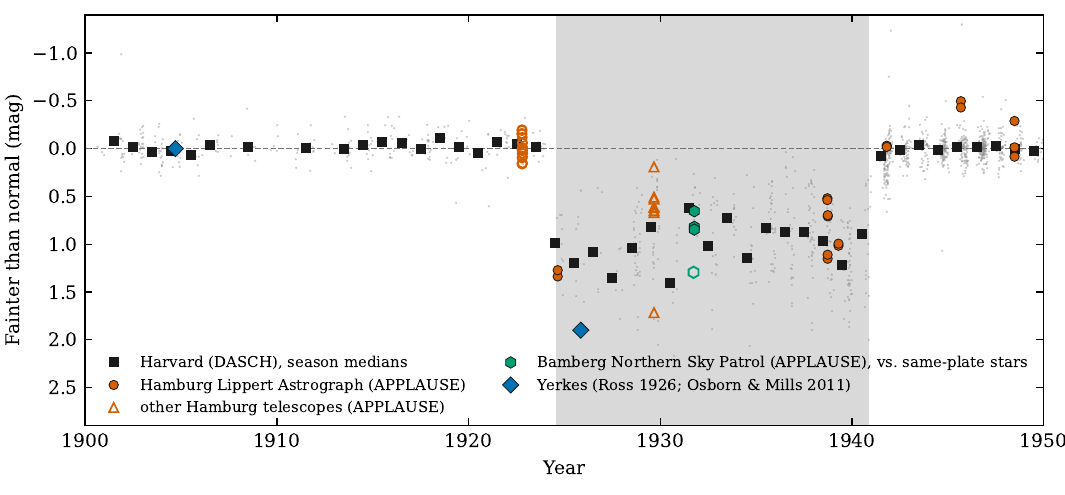}
\caption{The dimming in three plate archives. The horizontal axis is the year and the vertical axis is the brightness below normal in magnitudes, with fainter values lower. Squares are DASCH season medians for the years with at least five clean detections, with individual clean detections in gray, relative to the DASCH normal brightness. Circles are measurements with the Hamburg Lippert Astrograph (open circles have errors larger than 0.30 mag) and triangles are measurements with two other Hamburg telescopes in 1929, all drawn open, both relative to the Lippert normal level. The 1922 October and 1941 October 24 Lippert plates define that level (Section~\ref{sec:lcmeasure}), so they lie near zero by construction. Hexagons are measurements on Bamberg Northern Sky Patrol plates with at least 20 comparison stars, relative to those stars (Section~\ref{sec:lcmeasure}). The open hexagon is fainter than the estimated faint limit of its plate. Other APPLAUSE plates are not shown. Diamonds are the \citet{Osborn2011} estimates from the two Yerkes plates compared by \citet{Ross1926} (1904 September, by Barnard, and 1925 November 8), relative to the 1904 plate. The dashed line marks normal brightness, and the shading spans 1924.55--1940.90. See Section~\ref{sec:archives}.\label{fig:archives}}
\end{figure*}

In Figure~\ref{fig:archives}, we plot the depth of the dimming in the DASCH, APPLAUSE, and Yerkes data. All 10 measurements with the Hamburg Lippert Astrograph during the dimming, on 5 plates, lie 0.52--1.34 mag below its normal level: 1.27--1.34 mag on 1924 August 24, 0.52--1.15 mag on three plates in 1938, and 0.99--1.02 mag in 1939. Five later Lippert measurements give a median 0.29 mag brighter than that level and span 0.6 mag, so these depths carry a zero-point uncertainty of up to 0.3 mag. Plates from two other Hamburg telescopes in 1929 also show the star faint, by 0.2--1.7 mag relative to the Lippert normal level, which we did not measure for these telescopes. One of these plates holds two exposures that give measurements 1.5 mag apart, with the star 86 and 146 pixels from the plate edge. On the four Bamberg plates with at least 20 comparison stars, from 1931 September 26 and October 11, YZ Cep lies 0.66--1.29 mag below normal. On each plate, the offset of YZ Cep exceeds those of all 20--23 comparison stars, which scatter by 0.22--0.28 mag, so the depths are 3.0--4.6 times this scatter. We do not use the other nine Bamberg plates from 1930 to 1938, which have at most four unflagged comparison-star detections each. After 1941, APPLAUSE shows the star near normal brightness except on two single plates in 1959, each taken 1.1 hr from a plate of the same night that shows normal brightness. The Yerkes estimates of \citet{Osborn2011} place the star 1.9 mag fainter in 1925 than in 1904.

\subsubsection{Tests for Photometric Artifacts} \label{sec:artifacts}

\begin{figure*}[ht!]
\plotone{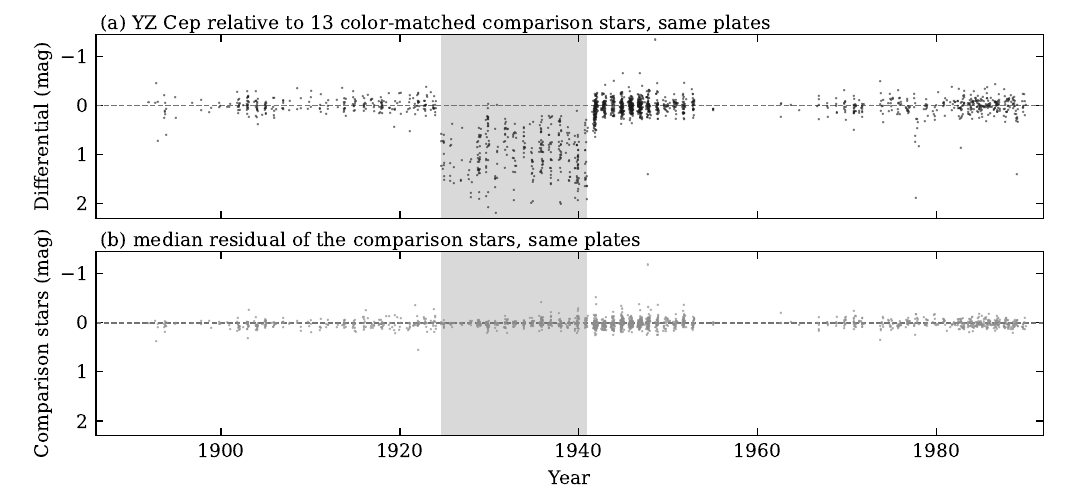}
\caption{Same-plate test. In both panels the horizontal axis is the year and the vertical axis is in magnitudes, with fainter values lower. (a) YZ Cep minus the median residual of the color-matched comparison stars on the same plate (at least three of the 13 per plate), for detections that pass the first flag set, relative to its median outside the dimming. (b) The median residual of the comparison stars on the same plates. Dashed lines mark zero, and the shading spans 1924.55--1940.90. See Section~\ref{sec:artifacts}.\label{fig:controls}}
\end{figure*}

In Figure~\ref{fig:controls}, we plot YZ Cep relative to its 13 color-matched comparison stars on the same plates. First, on 339 of the 341 plates from the dimming with at least three comparison stars, YZ Cep is fainter than the comparison stars, by a median 0.937 mag, while the comparison stars' own median residual on those plates is $-0.002$ mag. Restricted to clean detections, 306 of 307 plates show YZ Cep faint, by a median 0.953 mag.

Second, the two series recorded the same pattern. The 1.5 inch Cooke lenses gave median magnitudes of 12.050, 12.941, and 12.057 before, during, and after the dimming (170, 98, and 298 clean detections), and the 16 inch Metcalf doublet gave 12.021, 13.143, and 12.042 (21, 35, and 17 clean detections).

Third, the 18 nearest field stars of similar brightness show median offsets of $-0.055$ to $+0.048$ mag during 1924.3--1941.0. In the 5 yr bins centered on 1925.5 and 1930.5, their medians range from $-0.051$ to $+0.072$ mag and from $-0.062$ to $+0.057$ mag, while the clean detections of YZ Cep in those bins have median depths of 0.84 and 0.91 mag.

Fourth, the median ellipticity of clean detections is 0.271 before, 0.288 during, and 0.240 after the dimming, and the median image width relative to the series median is 1.000 before and after and 0.924 during the dimming. Detections flagged as plate defects or blends are more common during the dimming (13.6\% of detections, against 5.9\% before and 8.2\% after), but clean detections alone give median magnitudes of 12.045 before, 13.011 during, and 12.069 after the dimming.

Fifth, the brightest Gaia DR3 source within $25\arcsec$ of YZ Cep ($G=14.61$, $G_{\rm BP}-G_{\rm RP}=2.02$, parallax $0.369\pm0.018$ mas; note to Table~\ref{tab:properties}) lies $9\farcs3$ away and supplies 5.3\% as much $G$-band light and 2.5\% as much $G_{\rm BP}$-band light as YZ Cep. The other 13 Gaia DR3 sources within $25\arcsec$ are at least 5.9 mag fainter than YZ Cep, and no Gaia DR3 source within $90\arcsec$ supplies more than 13\% as much $G$-band light.

\subsection{Properties and Age of YZ Cep} \label{sec:host}

In Table~\ref{tab:properties}, we list the properties of YZ Cep. The Gaia DR3 parallax gives a distance of $254.7\pm2.1$ pc. The four pipeline effective temperatures have a mean of 5880 K and a scatter of 93 K. We adopted $T_{\rm eff}=5880\pm100$ K, $[{\rm M/H}]=-0.10\pm0.07$, and $\log g=4.34\pm0.12$.

\begin{deluxetable}{lll}
\tablewidth{0pt}
\tablecaption{Properties of YZ Cep \label{tab:properties}}
\tablehead{
\colhead{Quantity} & \colhead{Value} & \colhead{Reference}}
\startdata
Gaia DR3 ID & 2198490988845341184 & 1 \\
R.A. (ICRS, J2000.0) & 22:18:01.22 & 1 \\
Decl. (ICRS, J2000.0) & +57:17:17.2 & 1 \\
$l$, $b$ & $103\fdg338$, $+0\fdg372$ & 1 \\
Parallax (mas) & $3.926\pm0.033$ & 1 \\
Distance (pc) & $254.7\pm2.1$ & 2 \\
$G$, $G_{\rm BP}-G_{\rm RP}$ & 11.425, 0.853 & 1 \\
RUWE & 1.615 & 1 \\
Astrometric excess noise (mas) & 0.341 & 1 \\
\texttt{ipd\_frac\_multi\_peak} (\%) & 67 & 1 \\
Spectral type & G0V & 3 \\
$T_{\rm eff}$ (K) & $5880\pm100$ & 4 \\
$[{\rm M/H}]$ & $-0.10\pm0.07$ & 4 \\
$\log g$ (cgs) & $4.34\pm0.12$ & 4 \\
$A_V$ (mag) & 0.32 & 5 \\
Age (Gyr) & 9.0 (7.0--11.0) & 5 \\
Mass ($M_\odot$) & 0.952 (0.911--0.997) & 5 \\
Luminosity ($L_\odot$) & 1.48 (1.29--1.70) & 5 \\
Radius ($R_\odot$) & 1.17 & 5 \\
\ion{Li}{1} 6708 \AA\ EW (m\AA) & 35--70 & 6 \\
\ion{Ca}{2} IRT activity index (nm) & $-0.013\pm0.001$\tablenotemark{a} & 7 \\
$\log(L_X/L_{\rm bol})$ & $<-3.5$ & 8 \\
$(U,V,W)_{\rm LSR}$ (km s$^{-1}$) & (+3.1, +4.4, +19.4) & 9
\enddata
\tablecomments{RUWE: renormalized unit weight error; EW: equivalent width; IRT: infrared triplet; $L_X$: X-ray luminosity in the ROSAT band; $L_{\rm bol}$: bolometric luminosity; LSR: local standard of rest. The position is propagated from the Gaia DR3 epoch (J2016.0) to J2000.0. Ranges are 68\% intervals from the isochrone fit. The radius follows from $L$ and $T_{\rm eff}$. The Li equivalent width includes the \ion{Fe}{1} 6707.4 \AA\ blend, and its range reflects the placement of the continuum. The brightest Gaia DR3 source within $25\arcsec$, $9\farcs3$ away (Section~\ref{sec:artifacts}), is Gaia DR3 2198490993152996224.}
\tablenotetext{a}{Derived by Gaia with its photometric atmospheric parameters and not used (Section~\ref{sec:host}).}
\tablerefs{(1) Gaia DR3 \citep{GaiaCollaboration2023}; (2) this work, from the Gaia DR3 parallax; (3) \citet{Herbig1960}; (4) this work, from LAMOST and SDSS-V pipeline values; (5) this work, isochrone fit; (6) this work, LAMOST spectrum; (7) \citet{Lanzafame2023}; (8) this work, from ROSAT and XMM-Newton catalogs; (9) this work, with the solar motion of \citet{Schonrich2010}.}
\end{deluxetable}

\begin{figure}[ht!]
\centering
\includegraphics[width=0.5\textwidth]{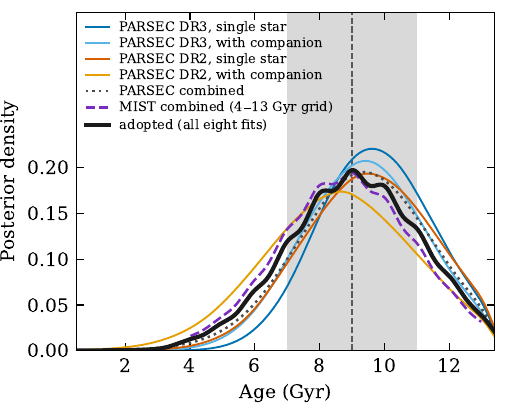}
\caption{Age posterior of YZ Cep. The horizontal axis is age in Gyr and the vertical axis is the posterior probability density. Thin colored lines show the four PARSEC fits: Gaia DR3 parallax with single-star light (dark blue) or with a coeval companion (light blue), and Gaia DR2 parallax with single-star light (vermilion) or with a companion (orange). The dotted gray line and the dashed purple line show the equal-weight combinations of the four PARSEC fits and of the four MIST fits. The individual MIST fits are not drawn, and the MIST grid spans 4--13 Gyr. The thick black line shows the adopted equal-weight combination of all eight fits. All curves are smoothed with a Gaussian kernel. The dashed vertical line and the shading mark the median (9.0 Gyr) and the 68\% interval (7.0--11.0 Gyr). See Sections~\ref{sec:properties} and \ref{sec:host}.\label{fig:age}}
\end{figure}

In Figure~\ref{fig:age}, we plot the age posterior of YZ Cep. The eight isochrone fits, combined with equal weights, give an age of 9.0 Gyr (68\% interval 7.0--11.0 Gyr; 95\% interval 5.0--13.0 Gyr) and $A_V=0.32$ mag. The upper end of the 95\% interval coincides with the upper edge of the MIST grid. The PARSEC fits alone give 9.25 Gyr (68\% interval 7.25--11.25 Gyr; 95\% interval 5.25--12.75 Gyr) and a probability of 0.986 that the star is older than the Sun. The MIST fits alone give 9.0 Gyr. Dropping the surface gravity, the $G_{\rm BP}-G_{\rm RP}$ color, or the $K_s$ magnitude from the PARSEC fit with the DR3 parallax and single-star light gives 10.0, 9.75, or 8.25 Gyr.

The \ion{Li}{1} 6708 \AA\ line in the LAMOST spectrum has an equivalent width of 35--70 m\AA\ including the \ion{Fe}{1} 6707.4 \AA\ blend, depending on the placement of the continuum, or 26--61 m\AA\ for lithium alone. In the compilation of \citet{Sestito2005}, stars near 5900 K with lithium widths of 45--59 m\AA\ have abundances $A({\rm Li})=2.4$--2.5, below the mean of $2.96\pm0.07$ for stars of $5900\pm150$ K in clusters of 0.1 Gyr and within the range of 2.25--2.58 spanned by four of the five means for clusters of 0.6--8 Gyr. H$\alpha$ is in absorption, with no emission core, in the LAMOST spectrum and in the Gaia DR3 astrophysical parameters \citep[pseudo-equivalent width $+0.151\pm0.120$ nm;][]{Creevey2023}. The Gaia DR3 \ion{Ca}{2} infrared-triplet activity index is $-0.013$ nm \citep{Lanzafame2023}, but Gaia derived it with its photometric atmospheric parameters, whose metallicity ($[{\rm M/H}]=-0.79$) disagrees with the spectroscopic values, so we do not use it. No X-ray source lies within $90\arcsec$ in the ROSAT All-Sky Survey catalogs or the XMM-Newton Slew Survey catalog. The four 2RXS sources within $0\fdg6$ have exposures of 510--590 s, and the faintest has a count rate of 0.022 counts s$^{-1}$, which implies a flux below about $2\times10^{-13}$ erg cm$^{-2}$ s$^{-1}$, or $\log(L_X/L_{\rm bol})<-3.5$. None of the eight TESS sectors shows a coherent period. In four of the five sectors with injection tests, the light curves limit sinusoidal semi-amplitudes to less than 12--20 parts per thousand for periods of 0.5--10 days (the fifth gives no limit below 20 parts per thousand), and the ASAS-SN light curves limit them to less than 28 parts per thousand (30 mmag) for periods of 2--25 days. YZ Cep is not a member of the young groups identified by \citet{Kerr2021}, and its space motion relative to the local standard of rest is $(U,V,W)=(+3.1,+4.4,+19.4)$ km s$^{-1}$. The matched-filter search of the APOGEE spectrum limits a cool (3900--4200 K) companion at the primary's radial velocity to less than 6.3\% of the primary's $H$-band flux (95\% confidence).

\subsection{Present-Day Photometry and Astrometry} \label{sec:today}

On 2015 November 4, ASAS-SN recorded YZ Cep 1.35, 1.38, and 1.42 mag below the medians of its three baseline windows (Section~\ref{sec:modernanalysis}), and on November 7 it recorded the star 0.63--0.71 mag below them. On 2015 November 6, 1.7 days after the ASAS-SN minimum, the OMC recorded YZ Cep 1.19 mag below the median of its other measurements. The OMC aperture includes 6\%--13\% of light from field stars. The ASAS-SN points on 2015 November 3 and 18 lie within 0.15 mag of normal. In the TESS light curves from 2019 to 2024, we found 19 dips 3.7\%--13.6\% deep and 0.4--5.5 days long, with no coherent period. The ten comparison stars on the same detectors show none. The Gaia DR3 source $9\farcs3$ from YZ Cep lies inside every TESS aperture and supplies 8.7\% as much light as YZ Cep in the TESS band, so its complete disappearance would produce a dip of at most 8.0\%. Four of the 19 dips are deeper than this. The yearly medians of the OMC (2003--2007 and 2011--2024) and ASAS-SN (2014--2025) photometry lie within 0.10 mag of normal, apart from the OMC year that contains the 2015 dip, and neither light curve shows a second long dimming. The Gaia DR3 RUWE, astrometric excess noise, and \texttt{ipd\_frac\_multi\_peak} of YZ Cep are 1.615, 0.341 mas, and 67\% (Table~\ref{tab:properties}), and Gaia DR3 contains no non-single-star solution for YZ Cep.

\subsection{Occurrence Rate} \label{sec:rate}

The search found one event among the $N_{\rm host}=196{,}180$ hosts. The pile-up-bin rule set aside 59 of the 198 long injections that the corrected pipeline recovered (30\%), so the completeness is $C=0.31$--0.40 (Table~\ref{tab:completeness}), and Equation~(\ref{eq:rate}) gives $R=(1.3\text{--}1.7)\times10^{-5}$ per star per century, with a 95\% Poisson interval of $3\times10^{-7}$ to $9\times10^{-5}$. Counting all 218,695 target stars instead of the hosts lowers the rate by 10\%, and counting only the part of each light curve in which a 17 yr event fits entirely, or the narrower window used for the injections, raises it by 21\%--33\%.

\section{Discussion} \label{sec:discussion}

In Section~\ref{sec:interpretation}, we interpret the dimming and the properties of its host star. In Section~\ref{sec:causes}, we discuss what could have caused the dimming. In Section~\ref{sec:ratelimits}, we discuss the limits of the occurrence rate, and in Section~\ref{sec:comparison}, we compare YZ Cep with other long dimming events.

\subsection{The Dimming and Its Host Star} \label{sec:interpretation}

Plate archives contain systematic errors that can mimic slow variability. \citet{Hippke2016} found that these errors stay at or below about 0.2 mag per century for most constant stars in DASCH. YZ Cep dimmed by a median 1.10 mag on the deepest plates and brightened by 1.26 mag within 30 days at its main recovery (Section~\ref{sec:lightcurve}). Plates from three archives, with separate telescopes and calibrations, record the dimming (Section~\ref{sec:archives}). The 1925 November plate on which \citet{Ross1926} discovered the variability of YZ Cep falls within the dimming, so the variability that led to its discovery was this dimming. The five tests of Section~\ref{sec:artifacts} find no evidence of a photometric artifact. Comparison stars on the same plates stay flat, two telescopes record the same pattern, the nearest field stars show no comparable offsets in the same years, and clean detections alone show the full depth. The complete disappearance of the brightest Gaia DR3 neighbor within $25\arcsec$ would dim the blended image by less than 0.06 mag, and that of any DR3 source within $90\arcsec$ by less than 0.16 mag. The smaller image widths and the more frequent flags during the dimming are expected for a fainter star on the same plates. The rise of the median depth with plate depth, and the larger depth recorded by the deeper Metcalf plates than by the Cooke lenses, indicate that shallow plates recorded the star mainly in its brighter states, so the median of all detections (0.947 mag) underestimates the depth.

The June 27 non-detection and the flagged July detections suggest that the star was already faint by late June 1924. An equal-brightness binary in which one star is covered completely dims by at most $2.5\log2=0.753$ mag. The median depth on the deepest plates (1.10 mag), the median of all clean detections (0.947 mag), and 15 of the 17 season medians exceed this value, and at the deepest detection only 13.7\% of the normal $B$-band light remained, so if the dimming was an occultation, the covered star supplied at least 86\% of the system's $B$-band light. That star is the one that dominates the G0 spectrum. For a cool (3900--4200 K) companion at the primary's radial velocity, the APOGEE spectrum also limits its $H$-band flux to less than 6.3\% of the primary's. Being cooler than the primary, such a companion would supply an even smaller fraction of the $B$-band light. If the dimming was an occultation, the changes of up to 1.38 mag between nights 1--4 days apart (Section~\ref{sec:structure}) mean that the optical depth of the occulting material changed within days.

Two catalogs call YZ Cep young, from its variability and its infrared colors (Section~\ref{sec:intro}). The variability behind the variable-star classification includes the dimming reported here \citep{Hoffmeister1929,Jacchia1933,Boehme1937,Rosino1941}, and \citet{Herbig1960} listed the star among variables then classed with RW~Aurigae but classified its spectrum as G0V, with no note of emission or peculiarity. The other indicators of Section~\ref{sec:host} argue against youth. H$\alpha$ absorption shows no chromospheric emission, and the X-ray limit excludes the saturated emission, $\log(L_X/L_{\rm bol})\approx-3$, of young, rapidly rotating solar-type stars \citep{Wright2011}. Both diagnostics trace magnetic activity, so they form one line of evidence. The lithium line, which is weaker than in solar-type stars of 0.1 Gyr clusters, and the 9.0 Gyr isochrone age form two more. The rotation limits exclude only spot modulation with semi-amplitudes above 12--20 parts per thousand at periods of 0.5--10 days, so the absence of a rotation signal does not by itself exclude youth, and the space motion does not constrain the age. The warm infrared excess (Section~\ref{sec:intro}) does not by itself require youth, because extreme debris disks, warm dust that carries more than about 1\% of the stellar luminosity, are found around main-sequence stars older than 100 Myr, although their incidence declines after about 300 Myr \citep{Moor2024,Su2026}. The Gaia DR3 astrometry and image parameters of YZ Cep are typical of unresolved or partly resolved binaries \citep{Belokurov2020,Lindegren2021,Fabricius2021}, but Gaia DR3 contains no non-single-star solution for it \citep{GaiaCollaboration2023b}.

\subsection{Possible Causes of the Dimming} \label{sec:causes}

We consider three circumstellar explanations, but the present data establish none of them. A single collision, as proposed for ASASSN-21qj \citep{Kenworthy2023}, would have to produce debris that kept YZ Cep 0.6--1.4 mag below normal in every season for 16 yr, then let the star brighten by 1.26 mag within about 30 days and return fully to normal within a further 0.9 yr. A disk or ring around YZ Cep could have tilted into our line of sight and out again under the torque of a companion, as in KH~15D \citep{Winn2004,Chiang2004}. A disk around a companion could have passed in front of YZ Cep, as proposed for $\epsilon$~Aur, TYC~2505-672-1, Gaia17bpp, and ASASSN-24fw. Because DASCH and the modern photometry show no second dimming (Sections~\ref{sec:lightcurve} and \ref{sec:today}), this picture requires an orbital period longer than about 100 yr.

We cannot exclude a foreground interstellar cloud, but such a cloud would have to change its extinction by 0.77--0.95 mag within 0.96--1.13 days (Section~\ref{sec:structure}). The present-day infrared excess shows that dust exists in the system today, not that it caused the dimming. The present-day dips (Section~\ref{sec:today}) show that the star still varies on timescales of days, but we do not interpret them here.

\subsection{Limits of the Occurrence Rate} \label{sec:ratelimits}

We did not measure the completeness of the visual review itself. In the pipeline, the dimming of YZ Cep appeared shallower than the shallowest injected dimmings. Its slow-mode profile had a range of 0.93 mag, against injected depths of at least 1.0 mag. Its season medians range from 0.62 to 1.41 mag below normal instead of holding a flat bottom, and the 1.0 mag triage cut would have set it aside had we not already identified it (Section~\ref{sec:yield}). We did not measure the completeness for dimmings shallower than 1.0 mag or for dimmings whose depth varies from season to season, so the completeness for events like that of YZ Cep may differ from $C$. Because $C$ omits the 1.0 mag cut (Section~\ref{sec:ratemethod}), the rate describes dimmings found by inspecting the review list before that cut, as YZ Cep was. In the 2,049 cones where the target cap applied, the ranking of Section~\ref{sec:sample} favored stars with fewer detections than their magnitude predicts, which may raise the share of stars that dimmed among the targets. The rate applies to stars with $10<B<13.5$, $|b|<10\arcdeg$, $0\arcdeg<l<240\arcdeg$, and $\delta>-25\arcdeg$, to dimmings deep and long enough to pass the detection thresholds of Section~\ref{sec:detection}, and to hosts that pass the cuts of Section~\ref{sec:cleaning}.

\subsection{Comparison with Other Long Dimming Events} \label{sec:comparison}

In Table~\ref{tab:comparison}, we compare YZ Cep with other long dimming events. The table is a selection of well-studied events, not a census. The longest of the other events, Gaia17bpp, lasted more than 6.5 yr around a giant star \citep{Tzanidakis2023}. Excluding the evolved hosts ($\epsilon$~Aur, TYC~2505-672-1, Gaia17bpp, and WISE~J005128.08+645651.7), the events in the table last from 24 days (KH~15D) to 500 days (ASASSN-21qj), and the dippers that \citet{Tzanidakis2025} found among ZTF main-sequence stars last from days to years. The dimming of YZ Cep lasted 16.4--17.2 yr. \citet{Tang2010} found variability on timescales of decades in K giants observed by DASCH, whereas YZ Cep is a G0 dwarf.

\begin{deluxetable*}{lllllll}
\tabletypesize{\scriptsize}
\tablewidth{0pt}
\tablecaption{Long Dimming Events \label{tab:comparison}}
\tablehead{
\colhead{Object} & \colhead{Host} & \colhead{Duration} & \colhead{Depth (mag)} & \colhead{Recurrence} & \colhead{Proposed occulter} & \colhead{References}}
\startdata
$\epsilon$ Aur & evolved F star & 18 months & \nodata & 27.1 yr & companion's disk & 1 \\
TYC 2505-672-1 & M giant & 3.45 yr & 4.5 & 69.1 yr & hot companion's disk & 2, 3 \\
Gaia17bpp & M giant & $>6.5$ yr & 4.5 & none in 66 yr & companion's disk & 4 \\
J1407 & 16 Myr K5 star & 56 days & $>3.3$ & single event & companion's rings & 5, 6 \\
KH 15D & young binary & 24 days & 3.5 & 48.35 days & precessing circumbinary disk & 7, 8, 9 \\
ASASSN-21qj & 300 Myr Sun-like star & 500 days & \nodata & single event & planetary-collision debris & 10 \\
ASASSN-24fw & F star & 8--8.5 months & 4.1 & 43.8 yr & companion's disk\tablenotemark{a} & 11, 12, 13 \\
WISE J005128.08+645651.7 & R CrB star & 3.5 yr & 1--1.4 & 65.7 yr & companion's disk & 14 \\
YZ Cep & 9 Gyr G0 dwarf & 16.4--17.2 yr & 1.10 (median)\tablenotemark{b} & none in 1887--1989 & unknown & this work
\enddata
\tablecomments{Values as reported in the references. DASCH covers YZ Cep in 1887--1989 (gap 1955--1962), and photometry from 2003 to 2025 (gap 2007--2011) shows dips but no second long dimming.}
\tablenotetext{a}{\citet{ForesToribio2025} propose a circumbinary disk instead.}
\tablenotetext{b}{On plates with limiting magnitudes of at least 14.5. The median of all clean detections is 0.95 mag, and the deepest detection is 2.16 mag below normal.}
\tablerefs{(1) \citet{Kloppenborg2010}; (2) \citet{Rodriguez2016}; (3) \citet{Lipunov2016}; (4) \citet{Tzanidakis2023}; (5) \citet{Mamajek2012}; (6) \citet{Kenworthy2015}; (7) \citet{Kearns1998}; (8) \citet{Winn2004}; (9) \citet{Chiang2004}; (10) \citet{Kenworthy2023}; (11) \citet{ForesToribio2025}; (12) \citet{Zakamska2026}; (13) \citet{Shah2026}; (14) \citet{Budaj2026}.}
\end{deluxetable*}

\newpage
\section{Conclusions and Future Work} \label{sec:conclusions}

We searched 218,695 stars with $10<B<13.5$ in 9,000 random fields near the Galactic plane for completed, years-long dimmings in a century of Harvard plates. The corrected pipeline placed 43\%--59\% of injected 1.0--2.5 mag dimmings lasting 12--20 yr on its review list. YZ Cep, a G0 dwarf at 255 pc, was the only star that survived the vetting and visual review. It dimmed by a median 1.10 mag in $B$ from 1924 to 1941, for 16.4 yr to its main recovery and at least 17.2 yr including a tail 0.2 mag below normal. Hamburg and Bamberg plates in APPLAUSE and the 1925 Yerkes plate of Ross's discovery also show the star faint, and same-plate comparison stars, two telescopes with plates before, during, and after the dimming, field stars, and image-quality checks find no evidence of a photometric artifact. Plate pairs taken 1--4 days apart during the dimming differ by 0.7--1.4 mag, and if the dimming was an occultation, the covered star supplied at least 86\% of the system's $B$-band light.

The lithium line, H$\alpha$ absorption, X-ray non-detection, and isochrone age of 9.0 Gyr (68\% interval 7.0--11.0 Gyr) of YZ Cep argue against youth, and the star belongs to none of the young groups of \citet{Kerr2021}. The star has a warm infrared excess and also dims irregularly in modern data. The present data do not establish whether a collision, a tilted disk around YZ Cep, or a disk around a companion caused the dimming, and the dimming lasted longer than the events in Table~\ref{tab:comparison} around hosts that are not evolved. This single event implies a rate of $(1.3$--$1.7)\times10^{-5}$ such dimmings per star per century (95\% Poisson interval $3\times10^{-7}$ to $9\times10^{-5}$).

The following observations can test for a companion, characterize the dust, and measure the color of the dimming. Gaia DR4, released in 2026 December,\footnote{\url{https://www.cosmos.esa.int/web/gaia/release}} provides epoch astrometry and lists a second source $0\farcs77$ east of YZ Cep, 1.87 mag fainter in $G$. High-resolution imaging (speckle interferometry or adaptive optics) can measure the colors of this source and detect companions at separations down to $0\farcs05$ (13 au at 254.7 pc). Radial-velocity monitoring can find a closer companion. A mid-infrared spectrum can test whether the warm dust shows silicate emission. Other plate archives that cover the 1920s and 1930s, such as Sonneberg's, may hold plates of the dimming in more than one band, and such plates would measure its color. Blind injection of dimmings into the visual review would measure the completeness of that step, which our rate does not include. Extending the search to other parts of the sky and other magnitude ranges would test the occurrence rate, which now rests on a single event. We will analyze the present-day dust, the possible companion, and the causes of the dimming in a separate paper.

\begin{acknowledgments}
We thank Peter Plavchan for his guidance.

This work has made use of data provided by Digital Access to a Sky Century @ Harvard (DASCH), which has been partially supported by NSF grants AST-0407380, AST-0909073, and AST-1313370. Work on DASCH Data Release 7 received support from the Smithsonian American Women's History Initiative Pool.

This research was made possible through the use of the AAVSO Photometric All-Sky Survey (APASS), funded by the Robert Martin Ayers Sciences Fund and NSF AST-1412587.

Funding for APPLAUSE has been provided by DFG (German Research Foundation, Grant), Leibniz Institute for Astrophysics Potsdam (AIP), Dr. Remeis Sternwarte Bamberg (University Nuernberg/Erlangen), the Hamburger Sternwarte (University of Hamburg) and Tartu Observatory. Plate material also has been made available from Th\"uringer Landessternwarte Tautenburg, and from the archives of the Vatican Observatory.

This work has made use of data from the European Space Agency (ESA) mission Gaia (\url{https://www.cosmos.esa.int/gaia}), processed by the Gaia Data Processing and Analysis Consortium (DPAC, \url{https://www.cosmos.esa.int/web/gaia/dpac/consortium}). Funding for the DPAC has been provided by national institutions, in particular the institutions participating in the Gaia Multilateral Agreement.

Guoshoujing Telescope (the Large Sky Area Multi-Object Fiber Spectroscopic Telescope LAMOST) is a National Major Scientific Project built by the Chinese Academy of Sciences. Funding for the project has been provided by the National Development and Reform Commission. LAMOST is operated and managed by the National Astronomical Observatories, Chinese Academy of Sciences.

Funding for the Sloan Digital Sky Survey V has been provided by the Alfred P. Sloan Foundation, the Heising-Simons Foundation, the National Science Foundation, and the Participating Institutions. SDSS acknowledges support and resources from the Center for High-Performance Computing at the University of Utah. SDSS telescopes are located at Apache Point Observatory, funded by the Astrophysical Research Consortium and operated by New Mexico State University, and at Las Campanas Observatory, operated by the Carnegie Institution for Science. SDSS-V uses the Sloan 2.5 m \citep{Gunn2006} and du Pont \citep{Bowen1973} telescopes and the APOGEE \citep{Wilson2019} and BOSS \citep{Smee2013} spectrographs. The SDSS web site is \href{https://www.sdss.org}{www.sdss.org}. SDSS is managed by the Astrophysical Research Consortium for the Participating Institutions of the SDSS Collaboration, including the Carnegie Institution for Science, Chilean National Time Allocation Committee (CNTAC) ratified researchers, Caltech, the Gotham Participation Group, Harvard University, Heidelberg University, The Flatiron Institute, The Johns Hopkins University, L'Ecole polytechnique f\'{e}d\'{e}rale de Lausanne (EPFL), Leibniz-Institut f\"{u}r Astrophysik Potsdam (AIP), Max-Planck-Institut f\"{u}r Astronomie (MPIA Heidelberg), Max-Planck-Institut f\"{u}r Extraterrestrische Physik (MPE), Nanjing University, National Astronomical Observatories of China (NAOC), New Mexico State University, The Ohio State University, Pennsylvania State University, Smithsonian Astrophysical Observatory, Space Telescope Science Institute (STScI), the Stellar Astrophysics Participation Group, Universidad Nacional Aut\'{o}noma de M\'{e}xico (UNAM), University of Arizona, University of Colorado Boulder, University of Illinois at Urbana-Champaign, University of Toronto, University of Utah, University of Virginia, Yale University, and Yunnan University.

This research has made use of the NASA/IPAC Infrared Science Archive, which is funded by the National Aeronautics and Space Administration and operated by the California Institute of Technology. This publication makes use of data products from the Two Micron All Sky Survey, which is a joint project of the University of Massachusetts and the Infrared Processing and Analysis Center/California Institute of Technology, funded by the National Aeronautics and Space Administration and the National Science Foundation.

This paper includes data collected with the TESS mission, obtained from the MAST data archive at the Space Telescope Science Institute (STScI). Funding for US Institutions for the TESS mission is provided by the NASA Explorer Program. STScI is operated by the Association of Universities for Research in Astronomy, Inc., under NASA contract NAS5--26555. We acknowledge the use of TESS High Level Science Products (HLSP) produced by the Quick-Look Pipeline (QLP) at the TESS Science Office at MIT, which are publicly available from the Mikulski Archive for Space Telescopes (MAST). Funding for the TESS mission is provided by NASA's Science Mission directorate.

Based on data from the OMC Archive at CAB (INTA-CSIC), pre-processed by ISDC and further processed by the OMC Team at CAB. The OMC Archive is part of the Spanish Virtual Observatory project. Both are funded by MCIN/AEI/10.13039/501100011033 through grants PID2020-112949GB-I00 and PID2019-107061GB-C61, respectively.

This research has made use of data, software and/or web tools obtained from the High Energy Astrophysics Science Archive Research Center (HEASARC), a service of the Astrophysics Science Division at NASA/GSFC and of the Smithsonian Astrophysical Observatory's High Energy Astrophysics Division. This research has made use of the SIMBAD database, CDS, Strasbourg Astronomical Observatory, France \citep{Wenger2000}, and of the VizieR catalogue access tool, CDS, Strasbourg Astronomical Observatory, France (DOI: 10.26093/cds/vizier; \citealt{Ochsenbein2000}).
\end{acknowledgments}

\facilities{Gaia, LAMOST, Sloan, FLWO:2MASS, TESS, ASAS-SN, INTEGRAL, ROSAT, XMM, AAVSO(APASS), IRSA, MAST, HEASARC, CDS}

\software{daschlab \citep{Williams2024}, NumPy \citep{Harris2020}, SciPy \citep{Virtanen2020}, Astropy \citep{Astropy2013,Astropy2018,Astropy2022}, Matplotlib \citep{Hunter2007}, pandas \citep{McKinney2010}, astroquery \citep{Ginsburg2019}, Astrocut \citep{Brasseur2019}}

\bibliography{yzcep_paper1}{}
\bibliographystyle{aasjournalv7.1}

\end{document}